\documentclass[conference]{IEEEtran}
\usepackage{graphicx}
\graphicspath{{figures/}}

\usepackage[T1]{fontenc}
\usepackage[utf8]{inputenc}
\usepackage{amsmath,amssymb}
\usepackage{algorithm}
\usepackage{cite}
\usepackage{algpseudocode}
\usepackage{booktabs,multirow}
\usepackage{tikz}
\usetikzlibrary{shapes.geometric, arrows.meta, positioning, calc}
\usepackage[caption=false,font=footnotesize]{subfig}
\usepackage{placeins}

\begin{document}

\title{Joint Sparsity-Order and Variance Estimation from\\
Sparse Binary Compressive Measurements via Profile
Occupancy Energy Mixture (POEM)}

\author{
\IEEEauthorblockN{Sahil Chauhan}
\IEEEauthorblockA{
International Institute of Information Technology Bangalore\\
Bengaluru, Karnataka, India\\
csahil1606@gmail.com}
\and
\IEEEauthorblockN{Sreelakshmi K}
\IEEEauthorblockA{
Government Engineering College, Thrissur\\
Thrissur, Kerala, India\\
sreelakshmikottilil@gmail.com}
}

\maketitle

\begin{abstract}
The number of measurements required to reconstruct a signal using
compressed sensing is dependent on the signal’s sparsity order.
In many applications, the true sparsity order of the signal of interest as well as the coefficients’ distribution are unknown. In this paper, we develop a method called POEM (Profile Occupancy Energy Mixture) to estimate the sparsity order of a sparse signal as well as the variances of its components from multiple measurements with the same fixed sparse binary sensing matrix (BSM) of constant row degree. The coefficients of the signal are assumed to be independent Gaussian random variables, with distinct variances for the significant and background coefficients. Then, the row energies of the measurements have a hypergeometric mixture of chi-squared distributions. The parameters of this mixture, namely, the variance of the non-zero coefficients and the variance of the background noise, as well as the sparsity order of the signal, are estimated simultaneously. An empirical equation, obtained from the results of several Monte Carlo simulations, is used to determine the number of Gaussian measurements that are required to reconstruct a signal of given dimension and sparsity order using the Orthogonal Matching Pursuit (OMP) algorithm. The error of the sparsity order estimate using the ‘known noise’ estimator is about 2\% for 20 dB SNR and 125 observation rounds. Comparatively, other methods such as BSOE and KBSOE have lower estimation errors than Ravazzi’s methods for the test cases considered in this paper. The proposed estimator is also tested on signals with time-varying sparsity, compressible DeepMIMO channel responses, and single-molecule localization microscopy (SMLM) images.
\end{abstract}

\section{INTRODUCTION}

Compressed sensing (CS) enables the recovery of sparse signals from a
reduced number of linear measurements [1], [6]--[8]. The number of
measurements required for reliable recovery depends on the sparsity
order $k$ of the signal. The sparsity order also determines the number
of iterations in Orthogonal Matching Pursuit (OMP) when $k$ is used as
its stopping criterion [5]. However, $k$ is generally unknown before
acquisition.

In recent years several methods have been developed to estimate the sparsity of a signal directly from its compressive measurements.

Lopes [2] proposed estimating the numerical sparsity
$s(x)=\|x\|_1^2/\|x\|_2^2$ using Gaussian and Cauchy projections.
Ravazzi et al. [9] used sparsified Gaussian random matrices and a two-component Gaussian
mixture model for estimating the sparsity directly from compressive
measurements. The parameters of the model are estimated using the
expectation--maximization algorithm.

Thiruppathirajan et al. [3] proposed estimating the sparsity order of
sparse signals using sparse binary sensing matrices (BSMs) by detecting
zero or near-zero measurements and refining the
estimates using a Kalman-filter-based estimator in KBSOE.

In practice signals of interest are compressible, i.e. they are composed of a small number of significant coefficients and many other small coefficients. Thus the unknown active-coefficient and background variances have to be estimated as well as the sparsity order of the signal. Here we propose to estimate the sparsity order of the signal from multiple measurements of the same signal using the same fixed sparse binary sensing matrix.
\begin{equation}
y_B^{(r)}=\Phi_B x^{(r)},
\tag{1}
\end{equation}
where $\Phi_B\in\{0,1\}^{m_B\times n}$ is a binary sensing matrix with
constant row degree $d$. The same matrix is used across $R$
observation rounds. The unknown sparsity order and coefficient
variances are estimated from these binary measurements without
reconstructing the original signal.

The empirical relationship between the signal dimension, the sparsity order, and the required number of measurements for OMP reconstruction is studied in Section II. Here, the measurements for reconstruction are Gaussian, while the measurements used for the sparsity estimation in the proposed approach are BSM measurements as defined in (1). Thus, an estimate of $k$ is required before allocating the Gaussian measurement budget in the proposed approach.

The main contributions of this work are as follows:

\begin{enumerate}
\item A joint estimator of the sparsity order, active coefficient
variance, and background variance using a composite profile likelihood
based on the exact hypergeometric row-occupancy distribution and
multi-round $\chi^2$ row-energy statistics.

\item A data-dependent search bracket derived from second-order moments
and lower-tail energy statistics to restrict the numerical search for
the unknown sparsity order.

\item An empirical finite-dimensional OMP measurement rule and an
evaluation of the proposed estimator on synthetic and real signals.
\end{enumerate}

In Section II, we study the empirical measurement
requirement for OMP. In Section III, we formulate
the estimation problem. In Section IV, we describe
the related work and the signal model. In Section V,
we describe our estimator. In Section VI, we validate
our estimator on synthetic and real signals.

\setcounter{equation}{1}

\section{OMP requirement for empirical Gaussian measurements}
\label{sec:omp_measurement}

We want to calibrate the number of Gaussian measurements $m_G$ that
OMP needs, given signal dimension $n$ and sparsity order $k$.
The affine model can be made an affine function of $k$ for fixed $n$ and then precomputed slope and intercept can be used with a sparsity estimate. Logarithmic trend is a good start but it does not provide us with the constants for our recovery criterion. Thus we test the goodness of fit of the affine model and the prediction error of the model.

\subsection{Simulation protocol}

The experiments are run for 22 dimensions, from $n=512$ to $30{,}000$,
and 10 sparsity orders for each dimension,
\begin{equation}
k_j(n)=\operatorname{round}(jn/200),\qquad j=1,\ldots,10.
\label{eq:omp_k_grid}
\end{equation}
The index $j$ denotes the different sparsity options,
and $jn/200$ is rounded to the nearest integer. This results in 220 planned
$(n,k)$ pairs, with $k/n\approx0.005$--$0.05$. For each trial, we generate a real
signal $\mathbf{x}\in\mathbb{R}^n$ with exactly $k$ non-zero coefficients, on a
uniformly random support. The non-zero coefficients are drawn independently
from a standard Gaussian distribution. Independently of the signal, we
generate a sensing matrix $\boldsymbol{\Phi}_G\in\mathbb{R}^{m_G\times n}$
with independent Gaussian entries of mean zero and variance $1/m_G$. We then compute noiseless
measurements and the normalized reconstruction error,
\begin{equation}
\mathbf{y}_G=\boldsymbol{\Phi}_G\mathbf{x},\qquad
\mathrm{NRE}=\frac{\|\mathbf{x}-\hat{\mathbf{x}}\|_2}{\|\mathbf{x}\|_2},
\label{eq:omp_recovery_test}
\end{equation}
where $\mathbf{y}_G$ is the measurement vector, $\hat{\mathbf{x}}$ is the OMP
reconstructed signal (with up to $k$ iterations), and $\|\cdot\|_2$ is the
Euclidean norm. A trial is successful if $\mathrm{NRE}<10^{-4}$.
For each candidate $m_G$, we want at least 95 successes in 100
independent trials, and we reject a candidate if more than 5 trials fail. For each
trial, we generate a new signal and matrix.

We search for candidates by incrementing $m_G$ in steps of 10, between
\begin{equation}
\begin{aligned}
m_{\min}&=\max\{k+1,\lceil k\ln(n/k)\rceil\},\\
m_{\max}&=\min\{n-1,\operatorname{round}(5k\ln(n/k)),m_{\mathrm{mem}}\},
\end{aligned}
\label{eq:omp_search_range}
\end{equation}
where $\ln$ is the natural logarithm, $\lceil\cdot\rceil$ is the upward rounding
to integer, and $m_{\mathrm{mem}}$ is the maximum number of matrix rows allowed
by the 1~GiB storage limit. The first $m_G$ that passes is
$m_{G,\mathrm{emp}}(n,k)$, which is an empirical threshold on this grid, not the
exact minimum or a guaranteed recovery bound. Of the 220 $(n,k)$ pairs, 211 satisfy the recovery criterion,
while 9 are memory-limited.

\subsection{Affine model and evaluation}

For a fixed $n$, the least squares fit of $m_{G,\mathrm{emp}}\approx a_nk+b_n$ is computed, where $a_n$ and $b_n$ are the slope and intercept, respectively.
The coefficient of determination $R^2$ is between 0.9649 and 0.9994
for the 22 dimensions. For the 81 completed pairs, across 9 dimensions
from $10{,}000$ to $30{,}000$, we use another stage of least squares to find
$a_n\approx a_1n+a_2$ and $b_n\approx b_1n+b_2$. So we have 4 coefficients
$a_1,a_2,b_1,b_2$ that capture the dependence of the slope and
intercept on the dimension. After fitting all 81 pairs, we get
\begin{equation}
\begin{aligned}
\hat m_G(n,k)&=(a_1n+a_2)k+b_1n+b_2\\
&=(-1.68297\times10^{-6}n+4.75619)k\\
&\quad+8.21511\times10^{-3}n+74.31657.
\end{aligned}
\label{eq:omp_new_model}
\end{equation}
This is an affine function of $k$ for a fixed $n$. It is not a global
linear function of both variables, and we don't fit it to smaller
dimensions.

We use 5-fold cross-validation to evaluate the prediction error of the affine model on the held-out pairs. For each fold, we re-run both stages of fitting using only the other folds, and we predict the excluded thresholds. The prediction errors are compared against the logarithmic baseline $q(n,k)=k\ln(n/k)$, and the scaled version of the logarithmic baseline $\alpha q(n,k)+\beta$, with scale $\alpha$ and intercept $\beta$ fitted within each training fold. For $T=81$ out-of-fold predictions, let $m_i=m_{G,\mathrm{emp}}(n_i,k_i)$ and $e_i=\hat m_i-m_i$, where $(n_i,k_i)$ is the $i$-th tested pair, and $\hat m_i$ is its prediction using the model we are evaluating. The mean absolute error, root mean square error, and mean absolute percentage error are found as follows,
\begin{equation}
\begin{aligned}
\mathrm{MAE}&=\frac{1}{T}\sum_{i=1}^{T}|e_i|,&
\mathrm{RMSE}&=\sqrt{\frac{1}{T}\sum_{i=1}^{T}e_i^2},\\
\mathrm{MAPE}&=\frac{100}{T}\sum_{i=1}^{T}\frac{|e_i|}{m_i}.&&
\end{aligned}
\label{eq:omp_cv_metrics}
\end{equation}
We summarize the results below. MAE and RMSE are in measurements.

\begin{center}
\begin{tabular}{lrrr}
\toprule
Predictor & MAE & RMSE & MAPE (\%)\\
\midrule
$k\ln(n/k)$ & 790.82 & 943.89 & 29.27\\
Fitted logarithmic & 138.81 & 167.63 & 6.74\\
Two-stage affine & 57.67 & 74.38 & 3.57\\
\bottomrule
\end{tabular}
\end{center}

Our affine model reduces the MAE of the unscaled baseline by 92.71\%. For the fitted logarithmic model the MAE is reduced by 58.45\%. Note that these reductions are for prediction error, i.e. for the held-out pairs within the processed dimensions, and not for the recovery probability or prediction accuracy on unseen dimensions. The maximum completed sparsity is $k=1125$.

\subsection{Connection to sparsity estimation}

The above calibration for the number of Gaussian measurements to employ for signal recovery, is for known $k$. In order to employ the proposed Gaussian measurement allocation in practice, we need to first estimate $k$. Thus, in the next sections we estimate $\boldsymbol{\theta}=[k,\sigma_s^2,\sigma_i^2]^T$ from repeated binary measurements in (1).
$T$ is transpose, and $\sigma_s^2$, $\sigma_i^2$ are the significant coefficient and
background variances. We get a sparsity estimate $\hat{k}$, which we use
for our proposed Gaussian allocation
\begin{equation}
m_G^\star=\left\lceil\hat m_G(n,\hat{k})\right\rceil,
\label{eq:omp_plugin_budget}
\end{equation}
within the calibrated regime. This is the number of Gaussian
measurements per reconstructed signal, separate from the number of
binary measurements per round of observations $m_B$ that we use for
estimation. The experiments we report are for calibration of the budget.
We don't test this full estimated-$k$ reconstruction procedure, or
show the same recovery criterion for noisy or compressible signals.

\section{PROBLEM FORMULATION}

In this section we formalize the problem of joint estimation of sparsity order, the variance of the non-zero coefficients and the variance of the background noise from multiple measurements with the same fixed sparse binary sensing matrix (BSM) of constant row degree. The coefficients of the signal are assumed to be independent Gaussian random variables, with distinct variances for the significant and background coefficients. Then, the row energies of the measurements have a hypergeometric mixture of chi-squared distributions.
In the absence of any other information on $S$, the signal strength and the noise level, we wish to estimate $\theta=[k,\sigma_s^2,\sigma_i^2]^T$ using the measurements $Y_B=[y_B^{(1)},\ldots,y_B^{(R)}]^T$, where $S$ is the set of indices of the significant coefficients, with $k=|S|$.
\begin{equation}
\hat{\theta}
=
\operatorname*{arg\,max}_{\theta}
\ell_{\mathrm{comp}}(\theta;Y_B).
\tag{8}
\end{equation}

An estimate of $k$, $\hat{k}$, is used to determine the number of Gaussian measurements required for signal reconstruction using the empirical model developed in Section II.

\setcounter{equation}{8}
\section{Related Work and Signal Model}
\label{sec:prior_estimators}

\subsection{Existing Sparsity-Order Estimators}

To estimate the compressed sensing budget before recovery, we need to estimate $k$ from the measurements. Existing methods to estimate the sparsity order of a signal are summarized in Table~\ref{tab:prior_comparison} and differ in the parameters that need to be known in advance:

\begin{itemize}\setlength{\itemsep}{1pt}\setlength{\parskip}{0pt}
\item \textit{Dense projections:} Lopes~\cite{lopes2013,lopes2016} uses dense projections to estimate the numerical sparsity $s(\mathbf{x})=\|\mathbf{x}\|_1^2/\|\mathbf{x}\|_2^2$ of a signal without any prior information. However, the presence of non-zero entries in the background increases the estimate above $k$.
\item \textit{Sparsified Gaussian matrices:} Ravazzi \textit{et al.}~\cite{ravazzi2016,ravazzi2018} estimate the parameters of a two-component Gaussian mixture model (2-GMM) using Expectation--Maximization (EM) from a single round of measurements, $R=1$. This requires knowing the sparsity bound $k_{\max}$ (for $\gamma=8/k_{\max}$) and using large-system approximations.
\item \textit{Structured rank estimation:} Semper \textit{et al.}~\cite{semper2018} use the numerical rank of structured measurements such as Khatri--Rao or Vandermonde measurements to estimate $k$. However, these measurements are highly coherent and require careful thresholding.
\item \textit{Adaptive binary sensing and greedy solvers:} Thiruppathirajan \textit{et al.}~\cite{thiruppathirajan2021,thiruppathirajan2022} use the BSOE algorithm and its Kalman-filtered version, KBSOE, for adaptive binary sensing. In each round, a binary matrix is adapted and the number of measurements in the zero bin, $|y_m|\le\tau$, is counted. The estimate of $\tau$ uses an assumed energy ratio, $E_s$, of the signal to the background, and thus the background variance cannot be estimated. The thresholding used in the algorithm discards the active amplitudes. Adaptive greedy solvers such as SAMP~\cite{do2008} can recover the signal without knowing $k$ and thus cannot set the Gaussian budget, $m_G$, before the signal is acquired.
\end{itemize}

\begin{table*}[t]
\centering
\caption{Comparison of Sparsity-Order Estimators}
\label{tab:prior_comparison}
\footnotesize
\setlength{\tabcolsep}{4.5pt}
\begin{tabular}{@{}llllll@{}}
\toprule
Method & Sensing Matrix & Prior Information & Target & Background ($\sigma_i^2>0$) & Multi-Round ($R>1$) \\
\midrule
Lopes~\cite{lopes2013,lopes2016} & Dense Cauchy + Gaussian & None & $s(\mathbf{x})$ & Inflates estimate & No \\
Ravazzi \textit{et al.}~\cite{ravazzi2016,ravazzi2018} & $\gamma$-sparsified Gaussian & Sparsity bound ($k_{\max}$) & $k$ & Modeled (2-GMM) & No \\
Semper \textit{et al.}~\cite{semper2018} & Khatri--Rao / Vandermonde & Rank threshold & $k$ (rank) & Noise only & Optional \\
BSOE / KBSOE~\cite{thiruppathirajan2021,thiruppathirajan2022} & Deterministic, adapted binary & $E_s,\ \sigma_\vartheta^2$ & $k$ & Fixed via $E_s$ & Yes (Kalman) \\
\textbf{Proposed (POEM)} & Static random binary, $d$-regular & Sensor noise $\sigma_\vartheta^2$ & $k,\sigma_s^2,\sigma_i^2$ & Jointly estimated & Yes (scaled $\chi^2_R$) \\
\bottomrule
\end{tabular}
\vspace{-6pt}
\end{table*}

\subsection{Signal and Binary Measurement Model}

In order to include sensor noise, we extend Section~III to $R$ snapshots $\mathbf{x}^{(r)}\in\mathbb{R}^n$ (with $r=1,\dots,R$) of the same unknown support $S$ ($|S|=k\ll n$) of the signal. The entries of each snapshot are independent
zero-mean Gaussian variables with two different
variances:
\begin{equation}
x_j^{(r)} \sim
\begin{cases}
\mathcal{N}(0,\sigma_s^2), & j \in S \text{ (significant)}, \\
\mathcal{N}(0,\sigma_i^2), & j \notin S \text{ (background)},
\end{cases}
\label{eq:signal_prior}
\end{equation}
where $0 < \sigma_i^2 < \sigma_s^2$.

Each row of the static binary matrix $\boldsymbol{\Phi}_B\in\{0,1\}^{m_B\times n}$ contains $d$ ones placed uniformly without replacement, giving rise to noisy measurements
\begin{equation}
\mathbf{y}_B^{(r)} = \boldsymbol{\Phi}_B\mathbf{x}^{(r)} + \boldsymbol{\vartheta}^{(r)},
\label{eq:binary_measurement}
\end{equation}
where $\boldsymbol{\vartheta}^{(r)}\sim\mathcal{N}(\mathbf{0},\sigma_\vartheta^2\mathbf{I})$ has calibrated sensor noise variance $\sigma_\vartheta^2$. Since $S$ and $\boldsymbol{\Phi}_B$ are fixed across all rounds, each row of $\boldsymbol{\Phi}_B$ intercepts the same number of active elements $h_m = |\mathrm{supp}(\boldsymbol{\phi}_m)\cap S|$ and only the amplitudes of the elements change from round to round. The estimate of $k$, $\hat{k}$, is used to set the Gaussian budget $m_G^\star$ via~\eqref{eq:omp_plugin_budget}.

\section{Proposed Joint Sparsity and Variance Estimator}
\label{sec:proposed_estimator}

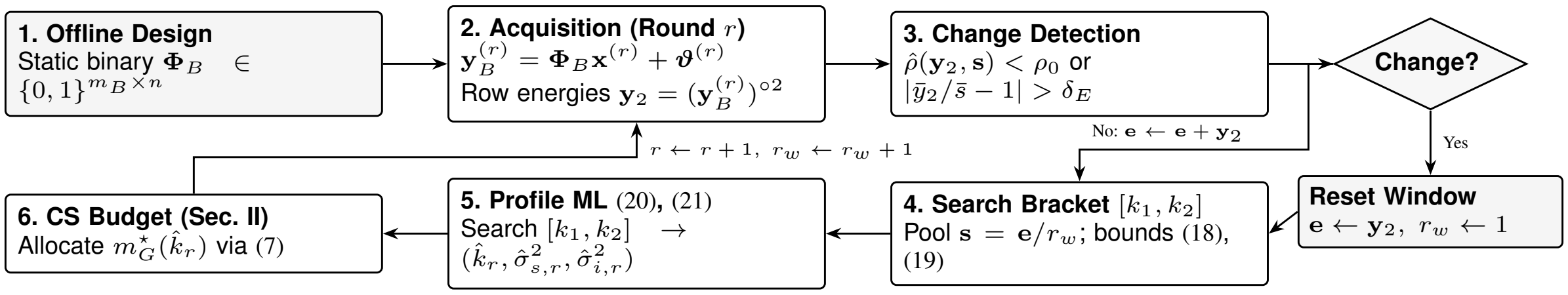
\begin{figure*}[t]
\centering
\begin{tikzpicture}[
    font=\sffamily\scriptsize,
    node distance=5.5mm and 6.5mm,
    block/.style={
        rectangle, draw=black, fill=white, rounded corners=1.5pt,
        text width=3.55cm, align=left, inner sep=3.5pt, line width=0.55pt
    },
    decision/.style={
        diamond, draw=black, fill=gray!6, aspect=2.1, inner sep=1.5pt,
        align=center, font=\sffamily\scriptsize, line width=0.55pt
    },
    resetblock/.style={
        rectangle, draw=black, fill=gray!8, rounded corners=1.5pt,
        text width=2.45cm, align=left, inner sep=3pt, line width=0.55pt, font=\sffamily\scriptsize
    },
    arrow/.style={-{Stealth[scale=0.8]}, draw=black, line width=0.55pt}
]
    \node[block, fill=gray!8] (init) {
        \textbf{1. Offline Design}\\
        Static binary $\boldsymbol{\Phi}_B \in \{0,1\}^{m_B \times n}$
    };
    \node[block, right=of init] (acq) {
        \textbf{2. Acquisition (Round $r$)}\\
        $\mathbf{y}_B^{(r)}=\boldsymbol{\Phi}_B\mathbf{x}^{(r)}+\boldsymbol{\vartheta}^{(r)}$\\
        Row energies $\mathbf{y}_2=(\mathbf{y}_B^{(r)})^{\circ 2}$
    };
    \node[block, right=of acq] (detect) {
        \textbf{3. Change Detection}\\
        $\hat{\rho}(\mathbf{y}_2,\mathbf{s})<\rho_0$ or\\
        $|\bar{y}_2/\bar{s}-1|>\delta_E$
    };
    \node[decision, right=of detect] (decision) {
        \textbf{Change?}
    };

    \node[resetblock, below=6.5mm of decision] (reset) {
        \textbf{Reset Window}\\
        $\mathbf{e}\leftarrow\mathbf{y}_2,\ r_w\leftarrow 1$
    };
    \node[block, below=6.5mm of detect] (bracket) {
        \textbf{4. Search Bracket $[k_1,k_2]$}\\
        Pool $\mathbf{s}=\mathbf{e}/r_w$; bounds~\eqref{eq:k1_lower_bound}, \eqref{eq:g0_envelope}
    };
    \node[block, left=of bracket] (profile) {
        \textbf{5. Profile ML~\eqref{eq:profile_loglik}, \eqref{eq:reparam}}\\
        Search $[k_1,k_2]\to(\hat{k}_r,\hat{\sigma}_{s,r}^2,\hat{\sigma}_{i,r}^2)$
    };
    \node[block, left=of profile] (alloc) {
        \textbf{6. CS Budget (Sec.~\ref{sec:omp_measurement})}\\
        Allocate $m_G^\star(\hat{k}_r)$ via~\eqref{eq:omp_plugin_budget}
    };

    \draw[arrow] (init) -- (acq);
    \draw[arrow] (acq) -- (detect);
    \draw[arrow] (detect) -- (decision);
    \draw[arrow] (decision.south) -- node[right, font=\tiny] {Yes} (reset.north);
    \draw[arrow] (reset.west) -- (bracket.east);
    \draw[arrow] (decision.west) -- ++(-2.5mm,0) |- ([yshift=3.2mm]bracket.north) -- (bracket.north)
        node[pos=0.15, above right, font=\tiny] {No: $\mathbf{e}\leftarrow\mathbf{e}+\mathbf{y}_2$};
    \draw[arrow] (bracket) -- (profile);
    \draw[arrow] (profile) -- (alloc);
    \draw[arrow] (alloc.north) |- ([yshift=-3.5mm]acq.south) -- (acq.south)
        node[pos=0.18, right, font=\tiny, align=left] {$r\leftarrow r+1,\ r_w\leftarrow r_w+1$};
\end{tikzpicture}
\caption{Operational pipeline of POEM. Each round updates the search bracket, profile maximum likelihood (ML) estimate, and Gaussian reconstruction budget $m_G^\star$; a detected support change resets the pooling window.}
\label{fig:pipeline_flowchart}
\vspace{-6pt}
\end{figure*}

In the following, the POEM pipeline is outlined in Fig.~\ref{fig:pipeline_flowchart}, consisting of modeling the per-row energy distribution, constructing a composite likelihood, bounding the sparsity search, and solving via profile maximum likelihood.

\subsection{Row Occupancy and Energy Model}
\label{sec:occupancy_model}

The average row energy over $R$ measurement rounds of $\boldsymbol{\Phi}_B$ is used to decouple the unknown parameters: the mixture weights are governed by the sparsity order $k$, while the signal and background variances are governed by the component energy levels.

Since each row of $\boldsymbol{\Phi}_B$ sums $d$ entries drawn without replacement from the $n$ coordinates of the signal ($k$ active), the number of active entries $H$ intercepted by a row follows a hypergeometric distribution~\cite{johnson2005}:
\begin{equation}
w_h(k) = P(H=h) = \frac{\binom{k}{h}\binom{n-k}{d-h}}{\binom{n}{d}},
\label{eq:hypergeom_weights}
\end{equation}
for $\max(0,d-n+k)\le h\le\min(d,k)$, with mean $\mathbb{E}[H]=dk/n$.

The measurement $y_{m,r}=\boldsymbol{\phi}_m^T\mathbf{x}^{(r)}+\vartheta_{m,r}$ is conditioned on $H=h$ and is a sum of $h$ active entries, $d-h$ background entries, and sensor noise. All terms in the sum are independent and zero-mean Gaussian. Thus, $y_{m,r}\mid h$ is zero-mean Gaussian with $d+1$ equally spaced variance levels:
\begin{equation}
V_h = h\sigma_s^2 + (d-h)\sigma_i^2 + \sigma_\vartheta^2 = d\sigma_i^2 + \sigma_\vartheta^2 + h\Delta,
\label{eq:conditional_variance}
\end{equation}
where $\Delta = \sigma_s^2 - \sigma_i^2$ is the active-to-background variance gap.

By averaging the squared energy of row $m$ over $R$ rounds, we sharpen the separation between the energy levels of the different mixture components:
\begin{equation}
s_m = \frac{1}{R}\sum_{r=1}^{R} y_{m,r}^2, \qquad m=1,\dots,m_B.
\label{eq:sample_energy}
\end{equation}
For fixed occupancy $h_m$, the scaled energy $R s_m / V_h$ follows a $\chi^2_R$ distribution with conditional density
\begin{equation}
f(s_m\mid h) = \frac{1}{\Gamma(R/2)}\left(\frac{R}{2V_h}\right)^{R/2} s_m^{R/2 - 1} \exp\!\left(-\frac{Rs_m}{2V_h}\right),
\label{eq:chi2_density}
\end{equation}
mean $V_h$, and variance $2V_h^2/R$. Thus, $s_m$ is minimal sufficient for $V_h$.

\textit{Remark:} Note that increasing $R$ narrows the mixture components, but the row occupancies $\{h_m\}$ remain fixed. Matrix-sampling variance thus sets an error floor governed by $m_B$, while $R$ controls the energy-level separation.

\subsection{Composite Marginal Likelihood}
\label{sec:composite_likelihood}

The marginal density of the row energy, $p(s_m\mid\boldsymbol{\theta})=\sum_{h=0}^d w_h(k)f(s_m\mid h)$, is given by averaging~\eqref{eq:chi2_density} with respect to the occupancy weights. The joint likelihood of all rows is intractable due to the shared columns, so we maximize the composite marginal log-likelihood~\cite{lindsay1988,varin2011}:
\begin{equation}
\ell_{\mathrm{comp}}(\boldsymbol{\theta};\mathbf{s})
= \sum_{m=1}^{m_B} \ln\!\left[\sum_{h=0}^{d} w_h(k)\, V_h^{-R/2} \exp\!\left(-\frac{Rs_m}{2V_h}\right)\right],
\label{eq:composite_loglik}
\end{equation}
where the constants that are independent of $\boldsymbol{\theta}$ have been omitted. Since each of the marginal densities is exact, the composite score is unbiased, and the estimator is consistent under weak inter-row dependence~\cite{lindsay1988,varin2011}.

\begin{figure*}[!t]
\centering
\subfloat[Mean SOEE versus SNR ($R=125$, $k=250$).]{%
    \includegraphics[width=0.46\textwidth]{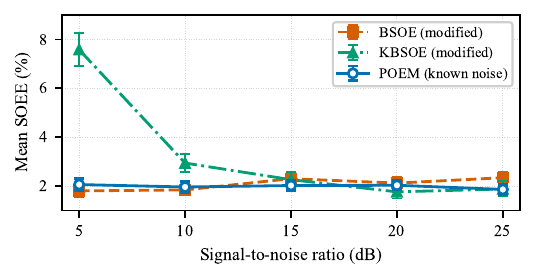}%
}
\hfill
\subfloat[Mean estimated versus true sparsity $k$ ($n=2500$, $\mathrm{SNR}=20$~dB, $R=25$).]{%
    \includegraphics[width=0.46\textwidth]{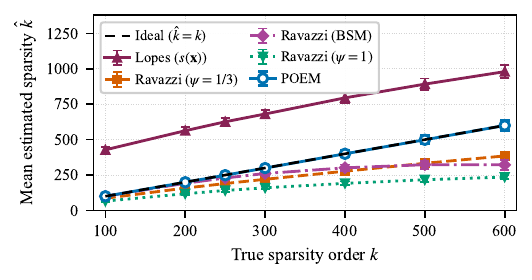}%
}
\caption{Accuracy comparison of POEM against prior estimators. (a)~Sparsity-order estimation error (SOEE) versus SNR for POEM (known noise) and modified BSOE/KBSOE implementations at $R=125$, $k=250$. (b)~Mean estimated sparsity versus true support size $k$ at $n=2500$, $\mathrm{SNR}=20$~dB, and $R=25$ against Ravazzi variants and Lopes (whose native target is numerical sparsity $s(\mathbf{x})$); the dashed ideal line ($\hat{k}=k$) visibly overlays POEM across the entire range.}
\label{fig:estimator_comparison}
\vspace{-10pt}
\end{figure*}

\subsection{Identifiability and Search Bracket $[k_1,k_2]$}
\label{sec:search_bracket}

In order to optimize the above expression quickly, we restrict $k$ to a bracket $[k_1,k_2]$ determined from the data. The mean row energy $\bar{s}$ depends only on the product $k\Delta$: a small support with strong entries produces the same mean as a large support with weak entries. The variance across the rows distinguishes between these two cases as it scales with $\Delta^2 k(n-k)$.

\textit{Proposition 1:} Let $\mu=\mathbb{E}[\bar{s}]$, $v=\mathrm{Var}(V_H)$, and $F=d(n-d)/(n-1)$. Then
\begin{equation}
\begin{aligned}
\mu &= d\sigma_i^2 + \sigma_\vartheta^2 + \frac{dk}{n}\,\Delta, \\
v &= \Delta^2 F\,\frac{k}{n}\left(1 - \frac{k}{n}\right).
\end{aligned}
\label{eq:moments}
\end{equation}
Given $\sigma_i^2$ and $\sigma_\vartheta^2$, the sparsity order $k$ is uniquely inverted as
\begin{equation}
k = \kappa(\mu,v,\sigma_i^2)
\triangleq \frac{n}{\,1 + v \,/\, \bigl(F\,[(\mu-\sigma_\vartheta^2)/d - \sigma_i^2]^2\bigr)\,}.
\label{eq:moment_inversion}
\end{equation}
\textit{Proof:} Solving the first line of~\eqref{eq:moments} for $\Delta = [(\mu-\sigma_\vartheta^2)/d - \sigma_i^2]\,n/k$ and substituting into the second gives
\begin{equation*}
v = F\left(\frac{\mu-\sigma_\vartheta^2}{d} - \sigma_i^2\right)^{\!2}\frac{n-k}{k},
\end{equation*}
which rearranges directly to~\eqref{eq:moment_inversion}. \hfill$\blacksquare$

\textit{Lower bound $k_1$:} Substituting the sample mean $\bar{s}$ for $\mu$, a 95\% delta-method upper confidence bound $\hat{v}_{\mathrm{hi}}$~\cite{davison1997} for $v$, and a floor estimate $\tilde{\sigma}_i^2$ derived from the 1\% quantile of $\mathbf{s}$ (capturing zero-occupancy rows) for $\sigma_i^2$ yields
\begin{equation}
k_1 = \max\!\left(1,\left\lfloor \kappa(\bar{s}, \hat{v}_{\mathrm{hi}}, \tilde{\sigma}_i^2) \right\rfloor\right).
\label{eq:k1_lower_bound}
\end{equation}
Since $\hat{v}_{\mathrm{hi}}$ and $\tilde{\sigma}_i^2$ err upward and each decreases $\kappa$, $k_1 \le k$ with high probability.

\textit{Upper bound $k_2$:} Zero-occupancy rows typically fall below $\tau = 0.65^2 \bar{s}$. Neglecting background and sensor noise, the tail probability below $\tau$ is bounded by
\begin{equation}
G_0(k) = w_0(k) + \sum_{h=1}^{d} w_h(k)\, P\!\left(\frac{R}{2},\,\frac{R}{2}\cdot\frac{0.65^2\,dk}{nh}\right),
\label{eq:g0_envelope}
\end{equation}
where $P(a,x)$ is the regularized lower incomplete gamma function. Because $G_0(k)$ decreases nearly monotonically (deviations $<10^{-3}$) and overstates the true tail probability, we set $k_2$ via bisection on $[k_1, n-d-1]$ as the smallest $k$ with $G_0(k)\le p_{\mathrm{lo}}$, where $p_{\mathrm{lo}}$ is the Wilson 95\% lower confidence bound~\cite{wilson1927} on the fraction of rows below $\tau$. Both $G_0$ and $p_{\mathrm{lo}}$ push $k_2$ upward, keeping the bracket conservative.

\subsection{Profile Maximum Likelihood Optimization}
\label{sec:profile_optimization}

For each candidate $k\in[k_1,k_2]$, we profile out the unknown variances:
\begin{equation}
\begin{aligned}
\ell_p(k) &= \max_{\sigma_s^2 > \sigma_i^2 > 0} \ell_{\mathrm{comp}}(k, \sigma_s^2, \sigma_i^2), \\
\hat{k} &= \arg\max_{k\in[k_1,k_2]} \ell_p(k).
\end{aligned}
\label{eq:profile_loglik}
\end{equation}
To enforce $\sigma_s^2 > \sigma_i^2 > 0$ using unconstrained optimization, we map $(u_1,u_2)\in\mathbb{R}^2$ via the per-entry scale $c = \bar{s}/d$:
\begin{equation}
\sigma_i^2 = c\,e^{u_1}, \qquad \sigma_s^2 = \sigma_i^2 + c\,e^{u_2}.
\label{eq:reparam}
\end{equation}
The scale $c$ keeps $(u_1,u_2)$ of order one for all signal-to-noise ratios, allowing us to use the same initialization for Nelder--Mead optimization~\cite{nelder1965} in the outer search over $k$:
\begin{enumerate}\setlength{\itemsep}{1pt}\setlength{\parskip}{0pt}
\item Evaluate $\ell_p(k)$ on a coarse grid in $[k_1,k_2]$ to find the mode $k_0$.
\item Refine over contiguous integers around $k_0$.
\item Fit a parabola through the peak and its two neighbors, rounding the vertex to obtain $\hat{k}$.
\end{enumerate}

\subsection{Complexity, Change Detection, and Operating Conditions}
\label{sec:matrix_parameters}

Acquisition can be done in $m_B d$ additions per snapshot (zero multiplications), and evaluating $\ell_p(k)$ for a candidate $k$ takes $O(m_B(d+1))$ operations. For time-varying supports (Step~3 in Fig.~\ref{fig:pipeline_flowchart}), POEM monitors the row-energy correlation $\hat{\rho}(\mathbf{y}_2,\mathbf{s})<\rho_0$ as well as the mean-energy shift $|\bar{y}_2/\bar{s}-1|>\delta_E$, and when either triggers, it resets the cumulative energy $\mathbf{e}$ as well as the window length $r_w$.

Finally, POEM relies on four operating conditions:
\begin{enumerate}\setlength{\itemsep}{1pt}\setlength{\parskip}{0pt}
\item \textit{Zero-mean finite-variance coefficients:} Gaussian entries give exact $\chi^2_R$ components; for non-Gaussian entries, the bracket holds exactly and the $\chi^2_R$ model acts as a CLT quasi-likelihood.
\item \textit{Quasi-stationary support:} $S$ stays fixed between change points.
\item \textit{Calibrated noise:} Sensor noise variance $\sigma_\vartheta^2$ is known.
\item \textit{Sparse row degree:} $d\ll n$ keeps row overlap weak.
\end{enumerate}

\section{Results and Discussion}
\label{sec:results}

\begin{table*}[!t]
\centering
\caption{Synthetic tracking checkpoints (transition at round 101; mean $\hat{k}\pm$ SD and RMSE; $\mathrm{SNR}=\infty$ matches $20$~dB)}
\label{tab:synthetic_tracking}
\footnotesize
\setlength{\tabcolsep}{4.5pt}
\renewcommand{\arraystretch}{0.88}
\begin{tabular}{@{}cc cc cc cc@{}}
\toprule
\multirow{2}{*}{SNR (dB)} &
\multirow{2}{*}{Round} &
\multicolumn{2}{c}{$200\rightarrow300$} &
\multicolumn{2}{c}{$400\rightarrow500$} &
\multicolumn{2}{c}{$100\rightarrow600$} \\
\cmidrule(lr){3-4} \cmidrule(lr){5-6} \cmidrule(lr){7-8}
& & Mean $\hat{k}\pm$ SD & RMSE
  & Mean $\hat{k}\pm$ SD & RMSE
  & Mean $\hat{k}\pm$ SD & RMSE \\
\midrule
20 & 100 & $199.7\pm3.66$ & 3.63
         & $399.5\pm7.25$ & 7.17
         & $99.2\pm2.61$ & 2.69 \\
20 & 101 & $360.4\pm213.15$ & 218.98
         & $516.2\pm170.45$ & 169.09
         & $461.3\pm435.21$ & 451.58 \\
20 & 200 & $303.9\pm17.94$ & 18.13
         & $499.8\pm7.93$ & 7.83
         & $558.1\pm125.56$ & 130.86 \\
\midrule
10 & 100 & $199.6\pm3.90$ & 3.88
         & $399.9\pm7.46$ & 7.38
         & $99.7\pm3.38$ & 3.37 \\
10 & 101 & $389.9\pm303.60$ & 312.98
         & $605.0\pm318.94$ & 331.98
         & $600.4\pm676.32$ & 667.62 \\
10 & 200 & $304.5\pm18.98$ & 19.28
         & $499.9\pm7.79$ & 7.69
         & $573.2\pm136.81$ & 137.73 \\
\midrule
0 & 100 & $199.8\pm14.73$ & 14.55
        & $396.2\pm19.69$ & 19.80
        & $100.7\pm16.32$ & 16.13 \\
0 & 101 & $211.8\pm176.41$ & 195.24
        & $1188.3\pm989.62$ & 1195.36
        & $1197.2\pm1319.81$ & 1433.53 \\
0 & 200 & $330.1\pm163.76$ & 164.48
        & $497.7\pm24.68$ & 24.47
        & $596.5\pm221.71$ & 218.95 \\
\bottomrule
\end{tabular}
\end{table*}

We assess our estimator using synthetic signals, DeepMIMO wireless channel and single-molecule localization microscopy (SMLM) images. We plot the mean sparsity-order estimation error (SOEE) comparisons. Tracking accuracy and energy-reference accuracy are summarized with
\begin{equation}
\begin{aligned}
\mathrm{RMSE} &= \sqrt{\frac{1}{T}\sum_{t=1}^{T}(\hat{k}_t-k_{\mathrm{ref}})^2},\\
\mathrm{MAPE}(\%) &= \frac{100}{T}\sum_{t=1}^{T}\left|\frac{\hat{k}_t-k_{\mathrm{ref}}}{k_{\mathrm{ref}}}\right|,
\end{aligned}
\label{eq:rmse_results}
\end{equation}
where $T$ is the number of trials. Let $k_{\mathrm{ref}}$ be the true support size of synthetic signals or energy-reference for DeepMIMO at each reported checkpoint.

\subsection{Multi-round accuracy and measurement cost}

For $R=125$ and 20 dB SNR, POEM has similar SOEE 
around 2\% as modified BSOE and KBSOE. For the 
known-noise version of POEM, it is close to 2\% 
for different SNRs in Fig.~2(a). Fig.~2(b) shows 
that the mean sparsity estimates for $R=25$ 
are close to the actual values. To compare with 
Lopes, note that Lopes' target is to estimate 
numerical sparsity $s(x)=\|x\|_1^2/\|x\|_2^2$. 
The estimation error is roughly 2.7--3.4\%. 
Hence we can say that compared to $k$, Lopes 
estimates numerical sparsity more accurately.

For the acquisition cost, we can see that for 
$R=125$, POEM needs about $3.1\times10^4$ binary 
measurements, while BSOE needs about 
$2.0\times10^4$ and KBSOE needs about 
$1.9\times10^4$. We need to consider accuracy 
rankings with the unequal measurement budget.

\subsection{Tracking synthetic sparsity changes}

For the synthetic experiments, we consider the transitions $200\rightarrow300$, $400\rightarrow500$, and $100\rightarrow600$ at round 101. The initial SNR is $\infty$, 20, 10, and 0~dB. In Table~\ref{tab:synthetic_tracking}, we report the pre-transition, transition, and final checkpoints for 20, 10, and 0~dB (noiseless $\mathrm{SNR}=\infty$ closely matches 20~dB and is omitted). For 20~dB, we have mean values 199.7, 399.5, 99.2 at round 100. For the smaller transitions, we have mean values 303.9 and 499.8 at round 200. The RMSE is 18.13 and 7.83, respectively. The larger transition is less reliable. We have the final estimate $558.1\pm125.56$ with RMSE 130.86. For 0~dB, even though we can have a mean estimate close to the target, the variability is still large. Hence, the recovery after a change depends on the magnitude of the transition and on the noise level.

\subsection{DeepMIMO wireless channels}

For compressible DeepMIMO channel responses \cite{deepmimo2019}, we let $k_{0.95}$ be the minimum number of largest-magnitude coefficients that contain at least 95\% of the signal energy. We summarize 100 trials with observation windows of length $n_{\mathrm{win}}$. We have MAPE 7.4\% for $R=20$. It increases to 35.7\% for $R=40$. It decreases to 12.4\% for $R=50$. We cannot consider these results as a controlled comparison of observation count, because the reference sparsity changes between checkpoints. We can see that the reported brackets cover the reference in all trials. However, the width of brackets and nonzero errors show that the coverage alone is not sufficient to ensure accurate estimation.

\subsection{SMLM images}

\begin{table}[!htbp]
\centering
\caption{SMLM Estimates for Frames 2391--2400 ($k_{\mathrm{ref}}=10.1$; Median and Coverage from 100-Trial Run)}
\label{tab:smlm}
\footnotesize
\setlength{\tabcolsep}{3.5pt}
\renewcommand{\arraystretch}{0.88}
\begin{tabular}{@{}ccccc@{}}
\toprule
$R$ & \multicolumn{2}{c}{Mean $\hat{k}\pm\mathrm{SD}$} & Med. & Cov.\\
\cmidrule(lr){2-3}
& 100 trials & 20 trials & & (\%)\\
\midrule
1  & $63.6\pm203.0$ & $45.9\pm106.5$ & 4.0  & 100\\
2  & $34.0\pm55.7$  & $41.5\pm57.0$  & 22.5 & 99\\
3  & $16.9\pm9.9$   & $17.4\pm9.1$   & 14.0 & 100\\
5  & $12.5\pm3.6$   & $12.8\pm3.3$   & 12.0 & 99\\
7  & $12.6\pm2.8$   & $12.2\pm2.6$   & 12.0 & 100\\
10 & $11.9\pm2.7$   & $11.3\pm2.5$   & 12.0 & 98\\
\bottomrule
\end{tabular}
\end{table}

We evaluate SMLM frames 2391--2400
(Table~\ref{tab:smlm}). We use the reported reference $k_{\mathrm{ref}}=10.1$. We consider experiments with 100 and 20 trials. For the 100-trial experiment, we have an estimate that changes from $63.6\pm203.0$ for $R=1$ to $11.9\pm2.7$ for $R=10$. For the 20-trial experiment, we have $11.3\pm2.5$ for $R=10$. The initial mean-median discrepancy indicates sensitivity to extreme estimates. The effective support can change due to blinking and off-state events. Hence, the fixed-support approximation is limited \cite{sage2015}.

Overall, we can improve the estimation stability with repeated observations. However, the performance depends on the support consistency, noise, and model suitability. We have to consider the stated references for the real-data results. For the synthetic comparisons, we have to consider the estimator targets and acquisition cost.

\section{Conclusion}

We have developed a statistical framework to estimate the sparsity order and the coefficient variances from sparse binary compressive measurements using multi-round composite likelihood. The framework uses a fixed-degree binary sensing matrix, exact hypergeometric models and multi-round energy aggregation. This improves the stability of the estimation and decreases the dependence on a predefined energy threshold. We have applied the framework to synthetic signals, to the DeepMIMO wireless channel models, and to single-molecule localization microscopy data. The results show that the framework can accurately estimate the sparsity order for moderate sparsity changes and stable support conditions. However, the framework's performance is affected by large changes in sparsity and by changes in the support of the signals. Thus, there are opportunities for further improvement.

\FloatBarrier

\begingroup
\def\IEEEbibitemsep{0pt}

\endgroup

\vspace{-4pt}
\begin{thebibliography}{99}
      \bibitem{candes2006compressive} E. J. Cand\`es, ``Compressive sampling,'' in \emph{Proc. Int. Congr. of Mathematicians}, Madrid, Spain, 2006, pp.
      1433--1452.
      \bibitem{lopes2013} M. E. Lopes, ``Estimating unknown sparsity in compressed sensing,'' in \emph{Proc. 30th Int. Conf. Mach. Learn. (ICML)}, Atlanta,
      GA, USA, 2013, pp. 217--225.
      \bibitem{thiruppathirajan2022} S. Thiruppathirajan, R. Lakshmi Narayanan, S. Sreelal, and B. S. Manoj, ``Sparsity order estimation for compressed
      sensing system using sparse binary sensing matrix,'' \emph{IEEE Access}, vol. 10, pp. 33370--33392, 2022, doi: 10.1109/ACCESS.2022.3161523.
      \bibitem{brunton2019} S. L. Brunton and J. N. Kutz, \emph{Data-Driven Science and Engineering: Machine Learning, Dynamical Systems, and Control}.
      Cambridge, U.K.: Cambridge Univ. Press, 2019.
      \bibitem{tropp2007} J. A. Tropp and A. C. Gilbert, ``Signal recovery from random measurements via orthogonal matching pursuit,'' \emph{IEEE Trans.
      Inf. Theory}, vol. 53, no. 12, pp. 4655--4666, Dec. 2007.
      \bibitem{donoho2006} D. L. Donoho, ``Compressed sensing,'' \emph{IEEE Trans. Inf. Theory}, vol. 52, no. 4, pp. 1289--1306, Apr. 2006.
      \bibitem{candes2006robust} E. J. Cand\`es, J. Romberg, and T. Tao, ``Robust uncertainty principles: Exact signal reconstruction from highly
      incomplete frequency information,'' \emph{IEEE Trans. Inf. Theory}, vol. 52, no. 2, pp. 489--509, Feb. 2006.
      \bibitem{foucart2013} S. Foucart and H. Rauhut, \emph{A Mathematical Introduction to Compressive Sensing}. New York, NY, USA: Birkh\"auser, 2013.
      \bibitem{ravazzi2018} C. Ravazzi, S. Fosson, T. Bianchi, and E. Magli, ``Sparsity estimation from compressive projections via sparse random
      matrices,'' \emph{EURASIP J. Adv. Signal Process.}, vol. 2018, art. 56, 2018, doi: 10.1186/s13634-018-0578-0.
      \bibitem{varin2011} C. Varin, N. Reid, and D. Firth, ``An overview of composite likelihood methods,'' \emph{Statistica Sinica}, vol. 21, no. 1, pp.
      5--42, 2011.
      \bibitem{deepmimo2019} A. Alkhateeb, ``DeepMIMO: A generic deep learning dataset for millimeter wave and massive MIMO applications,''
      arXiv:1902.06435, 2019.
      \bibitem{sage2015} D. Sage \emph{et al.}, ``Quantitative evaluation of software packages for single-molecule localization microscopy,'' \emph{Nature
      Methods}, vol. 12, pp. 717--724, 2015, doi: 10.1038/nmeth.3442.
      \bibitem{wilson1927} E. B. Wilson, ``Probable inference, the law of succession, and statistical inference,'' \emph{J. Amer. Stat. Assoc.}, vol. 22,
      no. 158, pp. 209--212, 1927.
      \bibitem{nelder1965} J. A. Nelder and R. Mead, ``A simplex method for function minimization,'' \emph{Computer Journal}, vol. 7, no. 4, pp. 308--313,
      1965, doi: 10.1093/comjnl/7.4.308.
      \bibitem{lopes2016} M. E. Lopes, ``Unknown sparsity in compressed sensing: Denoising and inference,'' \emph{IEEE Trans. Inf. Theory}, vol. 62, no. 9,
      pp. 5145--5166, Sep. 2016, doi: 10.1109/TIT.2016.2587772.
      \bibitem{ravazzi2016} C. Ravazzi, S. M. Fosson, T. Bianchi, and E. Magli, ``Signal sparsity estimation from compressive noisy projections via
      $\gamma$-sparsified random matrices,'' in \emph{Proc. IEEE ICASSP}, 2016, pp. 4029--4033, doi: 10.1109/ICASSP.2016.7472434.
      \bibitem{semper2018} S. Semper, F. R\"omer, T. Hotz, and G. Del Galdo, ``Sparsity order estimation from a single compressed observation vector,''
      \emph{IEEE Trans. Signal Process.}, vol. 66, no. 15, pp. 3958--3971, Aug. 2018, doi: 10.1109/TSP.2018.2841867.
      \bibitem{thiruppathirajan2021} S. Thiruppathirajan, R. Lakshmi Narayanan, S. Sreelal, and B. S. Manoj, ``Maximum likelihood estimation of
      time-varying sparsity level for dynamic sparse signals,'' \emph{IEEE Access}, vol. 9, pp. 136687--136701, 2021, doi: 10.1109/ACCESS.2021.3113871.
      \bibitem{do2008} T. T. Do, L. Gan, N. Nguyen, and T. D. Tran, ``Sparsity adaptive matching pursuit algorithm for practical compressed sensing,'' in
      \emph{Proc. 42nd Asilomar Conf. Signals, Syst., Comput.}, Pacific Grove, CA, USA, 2008, pp. 581--587.
      \bibitem{lindsay1988} B. G. Lindsay, ``Composite likelihood methods,'' \emph{Contemp. Math.}, vol. 80, pp. 221--239, 1988.
      \bibitem{davison1997} A. C. Davison and D. V. Hinkley, \emph{Bootstrap Methods and Their Application}. Cambridge, U.K.: Cambridge Univ. Press, 1997.
      \bibitem{johnson2005} N. L. Johnson, A. W. Kemp, and S. Kotz, \emph{Univariate Discrete Distributions}, 3rd ed. Hoboken, NJ, USA: Wiley, 2005.
      \end{thebibliography}
\end{document}